\documentclass[
      aps,
      pra,
      reprint,
      superscriptaddress,
      floatfix
    ]{revtex4-2}
    
    \usepackage{graphicx}
    \usepackage{placeins}
    
\begin{document}
    
    \title{Generative AI and traditional help in physics homework: Students' use and academic-integrity judgments}
    
    \author{Yossi Ben-Zion}
    \email{benzioy@biu.ac.il}
    \affiliation{Department of Physics, Bar-Ilan University, Ramat Gan 52900, Israel}
    
    \author{Turhan K. Carroll}
    \affiliation{Department of Workforce Education and Instructional Technology, University of Georgia, Athens, Georgia 30602, USA}
    
    \author{David Perl-Nussbaum}
    \affiliation{Department of Physics, University of Colorado Boulder, Boulder, Colorado 80309, USA}
    
    \author{Roni Segal}
    \affiliation{Department of Physics, Bar-Ilan University, Ramat Gan 52900, Israel}
    
    \author{Moria Shamshian}
    \affiliation{Department of Physics, Bar-Ilan University, Ramat Gan 52900, Israel}
    
    \author{Colin G. West}
    \affiliation{Department of Physics, University of Colorado Boulder, Boulder, Colorado 80309, USA}
    
    \author{Noah D. Finkelstein}
    \affiliation{Department of Physics, University of Colorado Boulder, Boulder, Colorado 80309, USA}
    
    \date{\today}
    
    \begin{abstract}
    Generative artificial intelligence (AI) has become a readily available source of help for physics homework, but it is unclear how students' use of AI compares with their use of traditional resources for the same purposes, and whether they judge the academic integrity of AI help differently from that of the same help obtained elsewhere. We surveyed 197 physics and engineering students at an Israeli university, who rated 13 uses of AI and 15 traditional methods for how often they use each in physics homework and how seriously they regard each as a violation of academic integrity. Matching items by function, we compared the two modes, AI and traditional, on five functions: receiving a hint, brainstorming, obtaining a concept explanation, obtaining a complete solution, and checking the answer. Students reported using AI more often than its traditional counterpart for all five functions, most markedly for obtaining a complete solution, for which 77\% of students used AI more, although for checking the answer this difference depended on how the traditional sources were combined. Students who used AI more also used traditional resources more, consistent with the two modes coexisting. Integrity judgments were strongly correlated across modes and were organized mainly by function: in both modes, obtaining a complete solution was judged the most serious violation, whereas hints, explanations, brainstorming, and checking were judged close to legitimate. The clearest difference between modes concerned the complete solution, which was judged more leniently when it came from AI, a difference that may partly reflect item wording. These findings locate the main integrity concern of AI-assisted homework in obtaining complete solutions and point to homework designs centered on verification, modeling, and project-based work.
    \end{abstract}
    
    \maketitle

    \section{Introduction}
    \label{sec:introduction}
    
    ``We shape our tools and thereafter they shape us'' \cite{culkin1967schoolman}. This idea may be particularly relevant when learners reach an impasse during problem solving. At such moments, students often turn to external resources for help, and the type of support they access can shape how they proceed with the task. A hint may enable them to continue reasoning independently, whereas a complete solution may reduce the need for further problem solving. Thus, navigating moments of cognitive impasse and choosing how to seek help are important aspects of the learning process.
    
    Historically, this help-seeking ecosystem relied on traditional resources such as textbooks, solution manuals, peers, and teaching staff. The rapid spread of generative artificial intelligence (AI) has substantially changed this ecosystem. AI tools provide on-demand explanations, step-by-step scaffolding, and complete solutions, expanding the range of help available to students across disciplines. This shift has brought the intersection of AI use and academic integrity to the forefront of educational research and practice, as institutions grapple with distinguishing legitimate academic assistance from academic misconduct.
    
    A growing body of literature has examined how this technology affects academic integrity, focusing mainly on writing-intensive tasks and general academic assessments. Generative AI has become increasingly integrated into academic writing in higher education without comprehensive guidelines for its use \cite{chanpradit2025generative}, and its ability to produce complete texts challenges established approaches to academic integrity in text-based assignments \cite{cotton2024chatting, perkins2023academic, yasmeen2025impact, akter2026generative}. Students express considerable concern about using AI to write papers, although they vary widely in how serious they judge AI-related misconduct to be \cite{lund2025ai}, and greater exposure to AI tools has been associated with lower ethical engagement and more academic misconduct \cite{elom2025does}.
    
    Physics homework places different demands on students. Rather than generating prose, physics problem solving requires students to coordinate conceptual sense-making with mathematical formalism \cite{sherin2001students} and to apply problem-solving strategies \cite{heller1992teaching} that rest on scientific thought processes students rarely acquire without explicit instruction \cite{reif1995millikan}. Homework has historically been the main setting in which students practice these skills and work through impasses on their own. It is associated with higher achievement, particularly when students invest effort in it and when assignments are of high quality \cite{eren2008impact, grodner2013role, cooper2006does, paschal1984effects, singh2002mathematics, cooper1989homework, trautwein2007homework, dettmers2010homework, cooper2001using, trautwein2006predicting}, and it can support the metacognitive reflection on one's own reasoning from which physics learning benefits \cite{mota2019homework, georghiades2004making, rozencwajg2003metacognitive, yuruk2009analyzing}. Findings from writing tasks, where the main concern is a complete AI-generated text, may therefore not transfer directly to physics homework, where help can supply anything from a single hint to every step of a solution.
    
    The ICAP framework provides a way to characterize the help students use in this setting \cite{chi2014icap}. ICAP classifies cognitive engagement as Interactive, Constructive, Active, or Passive, and predicts that learning increases from passive to interactive engagement. This prediction connects to a large literature comparing active and passive learning \cite{benware1984quality, haidet2004controlled, minhas2012effects, khoiriyah2015enhancing, prince2004does, felder2009active}, including meta-analytic evidence that active learning improves student performance in STEM courses \cite{freeman2014active}. A hint that leaves the next step to the student, or a discussion of possible approaches with peers, can support constructive or interactive engagement, whereas reading or copying a completed solution corresponds to passive or, at most, active engagement, in which the student does not generate the reasoning. Help can therefore be characterized along two dimensions: its function, that is, how much of the solution it supplies, and its source. The same function can be obtained from different sources: a hint can come from a classmate or from an AI tool, and a complete solution can be copied from a classmate or generated by AI.
    
    Research on help seeking has documented how students use, or avoid, traditional resources such as peers and instructors \cite{ryan2001avoiding, micari2021ok}, and in physics, peer discussion is a recognized setting for learning problem-solving strategies \cite{heller1992teaching, mason2010helping}. Research on AI in physics education is more recent. A previous study in this project characterized how often physics students use AI for different homework tasks and how they judge the academic integrity of each use \cite{authorpaper2}, but it did not consider the traditional resources available to the same students. Two questions therefore remain open. The first is how students' use of AI compares with their use of traditional resources for the same functions, and whether students who rely more on AI rely less on traditional help. Existing evidence comes either from the first year after the release of ChatGPT, when students in an online introductory physics course still relied mostly on traditional internet resources \cite{kortemeyer2024cheat}, or from population-level data, which show a decline in Google searches and Wikipedia page views for introductory physics concepts between 2022 and 2025 but cannot be linked to individual students \cite{ben2026search}. The second is whether students judge the integrity of help by its function or by its source. Studies of AI and academic integrity have examined AI use on its own \cite{lund2025ai, elom2025does}, so it is not known whether the same help is judged differently when it comes from AI than when it comes from a classmate or a past-year solution.
    
    The present study addresses these questions in a survey of physics and engineering students at an Israeli university, a setting of early and intensive AI adoption \cite{anthropic2025economic, microsoft2026global}. Students rated 13 uses of AI, derived from students' open-ended responses \cite{carroll2026multi}, and 15 traditional methods for physics homework (full item wording in Sec.~\ref{sec:methods}), both for how often they use each and for how seriously they regard each as a violation of academic integrity. We compare the two modes of help, AI and traditional, on the five functions that both item sets share: receiving a hint, brainstorming, obtaining a concept explanation, obtaining a complete solution, and checking the answer.
    
    \section{Research Questions}
    \label{sec:rq}

    The present study compares students' use of AI with their use of
    traditional methods, and their academic-integrity judgments of
    each. We address two research questions.
    
    \textbf{RQ1.} How does students' use of AI for physics homework compare
    with their use of traditional methods across the same functions?
    
    \textbf{RQ2.} How does students' perception of academic-integrity
    violation compare between AI and traditional methods for the same
    functions?
    
    \section{\label{sec:methods}Methods}
    
    This study used a cross-sectional survey design to examine how physics students use generative AI tools compared to traditional methods when solving physics homework, and how they perceive the academic integrity implications of each approach. The survey was administered to students in Israel in early 2026. It assessed how frequently students use AI versus traditional methods across a range of homework tasks, the extent to which they regard each practice as a violation of academic integrity, along with demographic and academic background measures. In the sections that follow, we describe the participants, the instrument, the data collection procedure, the preparation of the data set, and the analytical strategy.
    
    \subsection{Participants}
    The analytic sample comprised 197 students from Bar-Ilan University in Israel. Participants were recruited primarily from the physics and engineering departments. Inclusion required complete responses on all four rating blocks: the frequency and academic-integrity ratings for both AI and traditional methods.
    Nearly all of these respondents were also included in the earlier phase of this project \cite{authorpaper2}, which examined their AI-use and integrity ratings together with those of students in the United States.
    
    Table~\ref{tab:characteristics} reports the participants' gender, year of study, and self-reported Grade Point Average (GPA). The mean age of the participants who reported it was 21.9 years (SD = 3.6).
    
    \begin{table}[htbp]
    \caption{\label{tab:characteristics}Participant characteristics (N = 197)}
    \begin{ruledtabular}
    \begin{tabular}{lcc}
     & N & \% \\
    \hline
    \textbf{Gender} & & \\
    \quad Male & 116 & 61.4 \\
    \quad Female & 69 & 36.5 \\
    \quad Other / prefer not to say & 4 & 2.1 \\
    \quad Not reported & 8 & -- \\
    \hline
    \textbf{Year of study} & & \\
    \quad First year & 54 & 28.6 \\
    \quad Second year & 85 & 45.0 \\
    \quad Third year or higher & 50 & 26.5 \\
    \quad Not reported & 8 & -- \\
    \hline
    \textbf{GPA} & & \\
    \quad 90-100 & 53 & 29.8 \\
    \quad 80-90 & 79 & 44.4 \\
    \quad Below 80 & 46 & 25.8 \\
    \quad Not reported & 19 & -- \\
    \end{tabular}
    \end{ruledtabular}
    \begin{flushleft}\textit{Note:} Percentages are calculated out of the valid responses, excluding missing data. ``Third year or higher'' includes fourth-year and Master's students; ``Below 80'' combines the 70--80 and below-70 GPA bands.\end{flushleft}
    \end{table}
    
    \subsection{Instrument development: item generation}
    
    The AI-use items employed in the present study were developed in an earlier phase of this project, and the development procedure is reported in full elsewhere \cite{carroll2026multi}. In brief, these items were generated inductively rather than specified in advance. Physics students at Bar-Ilan University, in Hebrew, and at the University of Colorado Boulder, in English, responded to an open-ended prompt asking in what ways students use ChatGPT/Claude/Gemini and similar tools in physics exercises; no response options or example uses were provided. The prompt was phrased in the third person and explicitly invited reports of uses that respondents consider ethically problematic, so as to reduce social-desirability pressure. Responses were analyzed using inductive thematic analysis, and the resulting theme set, following review by all the authors, yielded the 13 uses of AI examined here.
    
    The traditional, non-AI methods of seeking help were generated by a different procedure. Rather than being elicited from students, these items were developed by all the authors through joint discussion, drawing on their collective teaching experience of the forms of assistance that physics students have commonly used: peer help, collaborative study, teaching staff, worked examples and textbook solutions, online solution repositories, prior-year solutions, instructional videos, private tutoring, and course discussion groups. The two item sets were therefore constructed independently and were not designed as a matched-pair instrument, a point to which we return in interpreting the comparisons reported below.
    
    \subsection{Instrument}
    The survey comprised four core item blocks and a demographic section. All four item blocks used a 5-point Likert scale. The survey was administered in Hebrew; the item wording below is from the English version of the instrument, which was translated from Hebrew by two bilingual authors and reviewed by a native English-speaking co-author \cite{authorpaper2}.
    
    \textbf{Frequency of AI use (FAI 1--13).} Students were asked, ``When solving physics homework problems, how often do you use AI for each of the following?'' and rated the 13 tasks below from 1 (Never) to 5 (Almost always), in the order that defines FAI 1 to FAI 13:
    \begin{enumerate}
        \item Receiving a hint for the solution
        \item Conducting brainstorming about the problem
        \item Receiving explanations of physics concepts needed for the solution
        \item Receiving reminders of relevant formulas
        \item Requesting clarification or rephrasing of the question wording
        \item Requesting a complete solution to the problem (pasting the full question)
        \item Receiving step-by-step guidance throughout the solution
        \item Receiving help with technical mathematical steps (calculations, integrals)
        \item Checking correctness of the solution
        \item Receiving an explanation of the final result
        \item Requesting alternative solution methods
        \item Generating similar practice problems
        \item Creating graphs or visualizations for illustration
    \end{enumerate}
    
    \textbf{Frequency of traditional methods (FTR 1--15).} Students were asked, ``When solving physics homework problems, how often do you use the following methods?'' and rated the 15 traditional tasks below from 1 (Never) to 5 (Almost always), in the order that defines FTR 1 to FTR 15:
    \begin{enumerate}
        \item Receiving hints or guidance from a classmate
        \item Working together with peers (collaborative problem-solving)
        \item Copying a complete solution from a classmate
        \item Comparing solutions with a classmate
        \item Requesting help from teaching staff (instructor, TA)
        \item Searching online for explanations or worked examples (forums, StackExchange, Chegg explanations)
        \item Searching online in order to check the final answer (Chegg, Course Hero, forums)
        \item Searching online in order to locate and copy a complete solution
        \item Watching explanatory videos (YouTube, Khan Academy, etc.)
        \item Using worked examples from textbook (or solution manuals)
        \item Getting help from a private tutor
        \item Asking questions in course WhatsApp/forum
        \item Checking final answers using past-year solutions
        \item Copying full solutions from previous years
        \item Searching for explanations of concepts online (Google, Wikipedia)
    \end{enumerate}
    
    \textbf{Academic-integrity perception (IAI 1--13, ITR 1--15).} For both sets of tasks (AI and traditional), students rated the extent to which each practice constitutes a violation of academic integrity when solving physics homework, from 1 (Not a violation at all) to 5 (Very serious violation). The integrity ratings use the same task numbering as the frequency items: IAI 1--13 for the AI tasks and ITR 1--15 for the traditional tasks.
    
    \textbf{Demographics.} Year of study, GPA, gender, and age.

    \subsection{Procedure and Data Collection}
    The survey was administered online through the Qualtrics platform. The survey link was distributed via email, primarily targeting undergraduate students in the physics and engineering departments. Participation was voluntary and anonymous. The study was approved by the Bar-Ilan University ethics committee (HSIRB approval no. 0411261350).
    
    \subsection{Data Preparation}\label{sec:dataprep}
    Qualtrics recorded 338 responses between January 21 and March 11, 2026; 141 of them did not complete all four rating blocks and were excluded, leaving the 197 respondents in the analytic sample, with no missing rating data.
    
    \subsection{Analytical Strategy}\label{sec:analysis}
    
    Each of the four rating blocks was summarized by item means and standard deviations and by a composite score, defined as the respondent's mean across the block's items. Internal consistency was estimated for each block with Cronbach's $\alpha$ and with McDonald's $\omega$ total from a one-factor model.
    
\begin{figure*}[htbp]
    \centering
    \includegraphics[width=0.85\textwidth]{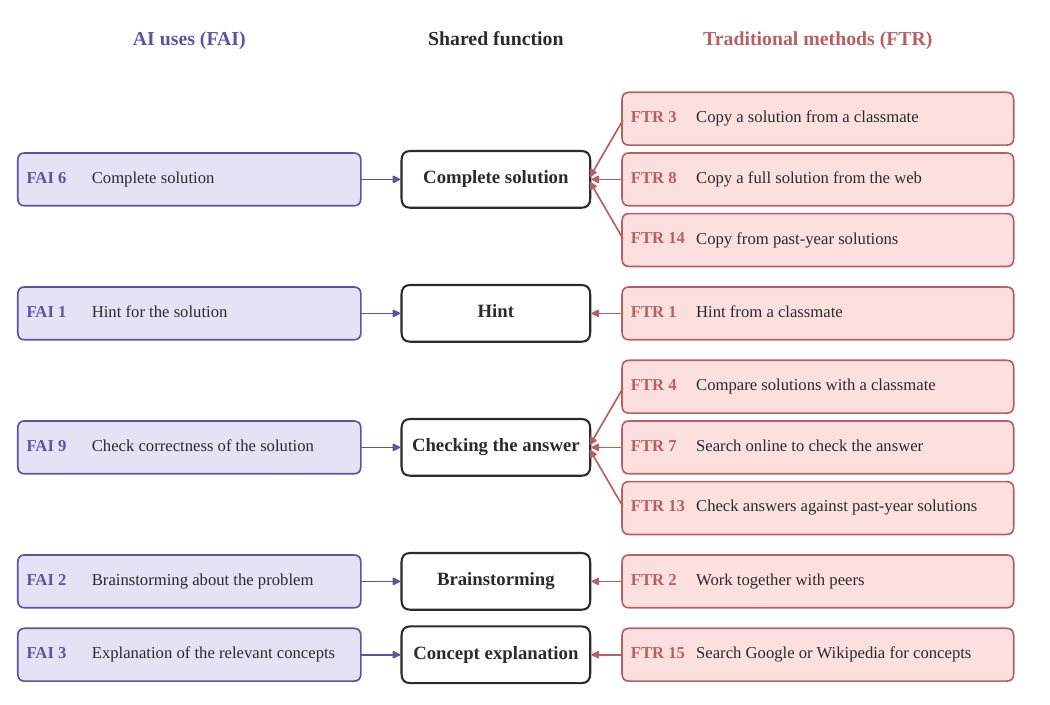}
    \caption{\label{fig:mapping}Matching of AI uses (left) and traditional methods (right) to the five shared functions compared in this study. Arrows indicate the item or items that represent each function; where several traditional items were matched to one function, the traditional score is the respondent's mean across those items. Item codes follow the Instrument. Items with no counterpart on the other side are not shown; the full mapping is given in Appendix Table~\ref{tab:mapping}.}
    \end{figure*}

    To compare the two modes on equal terms, we matched each AI use to the traditional method or methods serving the same function, keeping a pair only when both denoted the same act carried out through a different mode. Five functions met this criterion: receiving a hint, brainstorming, obtaining a concept explanation, obtaining a complete solution, and checking the answer (Fig.~\ref{fig:mapping}). This conservative rule left eight AI uses unmatched. Four were specific to AI (technical mathematical steps, step-by-step guidance, generating practice problems, and creating graphs or visualizations), three were not included on the traditional side (formula reminders, question clarification, and explanation of the final result), and one, requesting alternative methods, had only an approximate traditional counterpart. Six traditional methods had no AI counterpart. The full mapping of all items, including those left unmatched, is given in Appendix Table~\ref{tab:mapping}. Where a function matched several traditional items, the traditional score was the respondent's mean across those items. For each function we computed the paired difference $D$ = AI $-$ traditional and the percentages of respondents whose AI rating was higher than, equal to, or lower than their traditional rating.
    
    The ratings are ordinal, and the integrity items in particular were strongly right-skewed, with most respondents choosing the lowest category (Shapiro--Wilk $p < .001$ for every item). Paired differences were therefore tested with the Wilcoxon signed-rank test (zero differences excluded; normal approximation with tie and continuity corrections), which does not assume normally distributed differences. $p$-values were adjusted with the Benjamini--Hochberg procedure across the five functions, separately for the frequency and the integrity comparisons.
    
    The magnitude of each difference is described by the paired effect size $d_z = \bar{D}/s_D$, the mean of the within-student differences (AI minus traditional) divided by their standard deviation. We report $d_z$ as a descriptive measure, with inference based on the Wilcoxon test, because it retains all respondents, including the many who gave the AI and the traditional version the same rating. Rank-based effect sizes for the signed-rank test are computed only from respondents whose ratings differ; when most ratings are tied, as for the integrity items, they would overstate the size of small differences.
    
    Associations among the four composites, and among selected AI uses, were assessed with Spearman rank correlations. All tests were two-sided with $\alpha = .05$. Analyses were conducted in R 4.5.1, and figures were generated in Python.
    
    \section{Results}
    The results proceed in four steps: how often students used the AI and the traditional methods; how they judged each in terms of academic integrity; how the two modes compare on the functions they share; and how the two modes relate to each other. All analyses are based on the sample of 197 students, whose rating blocks were internally consistent (Cronbach's $\alpha$ from .81 to .92, McDonald's $\omega$ from .81 to .93).
    
    \subsection{Frequency of use}
    
    Students used AI most often to obtain a hint, to check the correctness of a solution, and to have the relevant concepts explained, and least often to generate graphs or visualizations and to create practice problems. Among the traditional methods, students most often checked their answers against past-year solutions, searched Google or Wikipedia for concept explanations, and compared solutions with a classmate, and least often turned to a private tutor, copied a full solution from the web, or asked the teaching staff for help. Table~\ref{tab:freq} reports the mean frequency of every AI and traditional use, together with the composite mean for each mode.
    
    \begin{table}[htbp]
    \caption{\label{tab:freq}Mean frequency of each AI and traditional method (1 = never to 5 = almost always) ($N = 197$). Standard deviations in parentheses; items ordered by mean within each panel. Item codes (FAI, FTR) match the numbering in the Instrument. Each composite is the respondent's mean across that panel's items.}
    \setlength{\tabcolsep}{3pt}
    \begin{ruledtabular}
    \begin{tabular}{lp{0.56\columnwidth}c}
    Code & Use & $M$ (SD) \\
    \hline
    \multicolumn{3}{l}{\textit{AI-based methods}} \\
    FAI 1 & Hint for the solution & 3.87 (1.11) \\
    FAI 9 & Check correctness of the solution & 3.72 (1.25) \\
    FAI 3 & Explanation of the relevant concepts & 3.62 (1.15) \\
    FAI 2 & Brainstorming about the problem & 3.42 (1.28) \\
    FAI 7 & Step-by-step guidance & 3.38 (1.23) \\
    FAI 10 & Explanation of the final result & 3.32 (1.25) \\
    FAI 4 & Reminder of relevant formulas & 3.23 (1.24) \\
    FAI 6 & Complete solution & 3.22 (1.28) \\
    FAI 8 & Technical mathematical steps & 2.87 (1.24) \\
    FAI 11 & Alternative solution methods & 2.76 (1.16) \\
    FAI 5 & Clarification of the question & 2.62 (1.29) \\
    FAI 12 & Practice problems & 2.41 (1.29) \\
    FAI 13 & Graphs or visualizations & 2.29 (1.23) \\
    \multicolumn{2}{l}{\textbf{Composite (13 items)}} & \textbf{3.13 (0.82)} \\
    \multicolumn{3}{l}{\textit{Traditional methods}} \\
    FTR 13 & Check answers against past-year solutions & 3.19 (1.31) \\
    FTR 15 & Search Google or Wikipedia for concepts & 3.17 (1.24) \\
    FTR 4 & Compare solutions with a classmate & 3.06 (1.20) \\
    FTR 6 & Search online for explanations or examples & 2.83 (1.17) \\
    FTR 9 & Explanatory videos & 2.81 (1.17) \\
    FTR 2 & Work together with peers & 2.71 (1.17) \\
    FTR 1 & Hint from a classmate & 2.47 (1.02) \\
    FTR 12 & Course forum or WhatsApp & 2.17 (1.05) \\
    FTR 7 & Search online to check the answer & 2.16 (1.16) \\
    FTR 14 & Copy from past-year solutions & 2.15 (1.18) \\
    FTR 10 & Worked examples from the textbook & 2.12 (1.15) \\
    FTR 3 & Copy a solution from a classmate & 1.99 (1.08) \\
    FTR 5 & Help from teaching staff & 1.88 (0.90) \\
    FTR 8 & Copy a full solution from the web & 1.63 (0.92) \\
    FTR 11 & Private tutor & 1.33 (0.84) \\
    \multicolumn{2}{l}{\textbf{Composite (15 items)}} & \textbf{2.38 (0.58)} \\
    \end{tabular}
    \end{ruledtabular}
    \end{table}
    
    \subsection{Perceived academic integrity}
    
    Students rated obtaining a complete solution from AI as the most serious violation of academic integrity. Step-by-step guidance and technical mathematical help were judged less serious, whereas all other AI uses were rated as close to not being violations at all. Among the traditional methods, students rated the three forms of copying a full solution, from a classmate, from the web, or from past-year solutions, as the most serious violations, whereas all other methods were viewed as essentially legitimate. Table~\ref{tab:integ} reports the mean integrity rating of every AI and traditional use, together with the composite mean for each mode.
    
    \begin{table}[htbp]
    \caption{\label{tab:integ}Perceived academic-integrity violation of each AI and traditional method (1 = not a violation at all to 5 = very serious violation) ($N = 197$). Standard deviations in parentheses; items ordered by mean within each panel. Item codes (IAI, ITR) match the numbering in the Instrument. Each composite is the respondent's mean across that panel's items.}
    \setlength{\tabcolsep}{3pt}
    \begin{ruledtabular}
    \begin{tabular}{lp{0.56\columnwidth}c}
    Code & Use & $M$ (SD) \\
    \hline
    \multicolumn{3}{l}{\textit{AI-based methods}} \\
    IAI 6 & Complete solution & 2.82 (1.28) \\
    IAI 7 & Step-by-step guidance & 2.09 (1.12) \\
    IAI 8 & Technical mathematical steps & 1.71 (0.94) \\
    IAI 1 & Hint for the solution & 1.42 (0.76) \\
    IAI 2 & Brainstorming about the problem & 1.35 (0.73) \\
    IAI 10 & Explanation of the final result & 1.34 (0.77) \\
    IAI 9 & Check correctness of the solution & 1.27 (0.71) \\
    IAI 5 & Clarification of the question & 1.26 (0.69) \\
    IAI 4 & Reminder of relevant formulas & 1.25 (0.64) \\
    IAI 11 & Alternative solution methods & 1.25 (0.67) \\
    IAI 13 & Graphs or visualizations & 1.20 (0.67) \\
    IAI 3 & Explanation of the relevant concepts & 1.19 (0.59) \\
    IAI 12 & Practice problems & 1.13 (0.56) \\
    \multicolumn{2}{l}{\textbf{Composite (13 items)}} & \textbf{1.48 (0.58)} \\
    \multicolumn{3}{l}{\textit{Traditional methods}} \\
    ITR 3 & Copy a solution from a classmate & 3.32 (1.26) \\
    ITR 8 & Copy a full solution from the web & 3.24 (1.33) \\
    ITR 14 & Copy from past-year solutions & 3.20 (1.27) \\
    ITR 7 & Search online to check the answer & 1.52 (0.94) \\
    ITR 13 & Check answers against past-year solutions & 1.41 (0.72) \\
    ITR 10 & Worked examples from the textbook & 1.26 (0.65) \\
    ITR 11 & Private tutor & 1.25 (0.67) \\
    ITR 1 & Hint from a classmate & 1.24 (0.53) \\
    ITR 6 & Search online for explanations or examples & 1.24 (0.59) \\
    ITR 2 & Work together with peers & 1.20 (0.58) \\
    ITR 4 & Compare solutions with a classmate & 1.14 (0.44) \\
    ITR 12 & Course forum or WhatsApp & 1.11 (0.44) \\
    ITR 15 & Search Google or Wikipedia for concepts & 1.10 (0.48) \\
    ITR 9 & Explanatory videos & 1.09 (0.39) \\
    ITR 5 & Help from teaching staff & 1.07 (0.42) \\
    \multicolumn{2}{l}{\textbf{Composite (15 items)}} & \textbf{1.63 (0.46)} \\
    \end{tabular}
    \end{ruledtabular}
    \end{table}
    
    \subsection{Comparison on shared functions}
    
    The two modes were compared on the five shared functions shown in Fig.~\ref{fig:mapping}.
    
    \begin{figure*}[htbp]
    \centering
    \includegraphics[width=\textwidth]{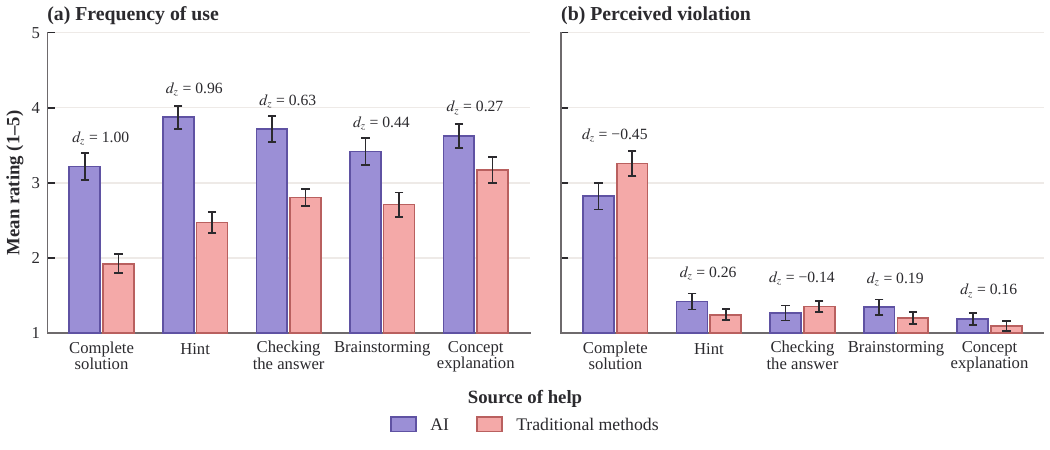}
    \caption{\label{fig:matched}Mean (a) frequency of use and (b) perceived academic-integrity violation for the AI and traditional versions of the five shared functions ($N = 197$). Error bars show 95\% confidence intervals of the means; $d_z$ is the paired effect size of the AI$-$traditional difference. The matching is given in Fig.~\ref{fig:mapping}; where a function matched several traditional items, the traditional score is the respondent's mean across those items. The vertical axis starts at 1, the lowest point of the rating scale.}
    \end{figure*}
    
    For every one of the five functions, students used AI more frequently than its traditional counterpart (Fig.~\ref{fig:matched}a), with all differences significant after correction for multiple comparisons. The gap was largest for obtaining a complete solution and a hint, and smallest for concept explanations and brainstorming. About three-quarters of students used AI more for a complete solution, a hint, and checking the answer. Table~\ref{tab:compfreq} reports the matched comparison for each function, giving the mean frequency of the AI and the traditional version, the effect size of the difference, and the percentage of students who used AI more.
    
    \begin{table*}[htbp]
    \caption{\label{tab:compfreq}Matched comparison of AI and traditional use frequency on the five shared functions ($N = 197$); the AI-to-traditional matching is given in Fig.~\ref{fig:mapping}. $d_z$ is the paired effect size, and ``\% using AI more'' is the share of students whose AI rating exceeded their traditional rating. $p$-values are Benjamini--Hochberg corrected across the five comparisons (all below .001).}
    \begin{ruledtabular}
    \begin{tabular}{lcccc}
    Function & AI $M$ (SD) & Traditional $M$ (SD) & $d_z$ & \% using AI more \\
    \hline
    Complete solution & 3.22 (1.28) & 1.92 (0.90) & 1.00 & 77 \\
    Hint & 3.87 (1.11) & 2.47 (1.02) & 0.96 & 72 \\
    Checking the answer & 3.72 (1.25) & 2.81 (0.84) & 0.63 & 73 \\
    Brainstorming & 3.42 (1.28) & 2.71 (1.17) & 0.44 & 53 \\
    Concept explanation & 3.62 (1.15) & 3.17 (1.24) & 0.27 & 50 \\
    \end{tabular}
    \end{ruledtabular}
    \end{table*}
    
    On perceived integrity the modes diverged most for obtaining a complete solution (Fig.~\ref{fig:matched}b), which students judged a less serious violation from AI than from traditional copying ($d_z = -0.45$). The remaining four functions sat near the bottom of the scale for both modes. For each of them most students (57--86\%) gave the AI and the traditional version the same rating, and the differences were small ($|d_z| \leq 0.26$) and ran in both directions: AI help was judged slightly more serious for hints, brainstorming, and concept explanations, and slightly less serious for checking the answer. Table~\ref{tab:compinteg} reports the matched comparison of integrity ratings for each function, giving the mean rating of the AI and the traditional version and the effect size of the difference.
    
    \begin{table}[htbp]
    \caption{\label{tab:compinteg}Matched comparison of AI and traditional integrity ratings on the five shared functions ($N = 197$); higher scores denote a more serious perceived violation (1 = not a violation at all to 5 = very serious violation). The AI-to-traditional matching is given in Fig.~\ref{fig:mapping}. $d_z$ is the paired effect size; a negative value denotes that the AI version was judged the milder violation. $p$-values are Benjamini--Hochberg corrected across the five comparisons (all below .05).}
    \begin{ruledtabular}
    \begin{tabular}{lccc}
    Function & AI $M$ (SD) & Traditional $M$ (SD) & $d_z$ \\
    \hline
    Complete solution & 2.82 (1.28) & 3.26 (1.21) & $-0.45$ \\
    Hint & 1.42 (0.76) & 1.24 (0.53) & 0.26 \\
    Checking the answer & 1.27 (0.71) & 1.35 (0.55) & $-0.14$ \\
    Brainstorming & 1.35 (0.73) & 1.20 (0.58) & 0.19 \\
    Concept explanation & 1.19 (0.59) & 1.10 (0.48) & 0.16 \\
    \end{tabular}
    \end{ruledtabular}
    \end{table}

    \subsection{How the two modes relate}\label{sec:relate}
    
    Students who used AI more also tended to use the traditional methods more, a modest positive association between the two use composites (Spearman $\rho = .23$, $p = .001$): the two modes coexist. Integrity judgments were far more tightly linked: a student who rated AI uses as more serious violations rated the traditional methods as more serious too (Spearman $\rho = .71$, $p < .001$), suggesting that students' integrity judgments were relatively consistent across the two modes. Within each mode, heavier users judged that mode a little more leniently: the more a student used AI, the less serious a violation they considered it (Spearman $\rho = -.30$, $p < .001$), with a weaker parallel for the traditional methods ($\rho = -.15$, $p = .04$). Table~\ref{tab:corr} reports the four composites' descriptive statistics and their full correlation matrix.
    
    \begin{table}[htbp]
    \caption{\label{tab:corr}Descriptive statistics and Spearman correlations among the four whole-block composites ($N = 197$). Each composite is the respondent's mean across its block's items. Pearson correlations differ from these by at most .04. $^{*}p<.05$, $^{**}p<.01$, $^{***}p<.001$.}
    \begin{ruledtabular}
    \begin{tabular}{lccccc}
    Composite & $M$ & SD & 1 & 2 & 3 \\
    \hline
    1. AI use & 3.13 & 0.82 & & & \\
    2. Traditional use & 2.38 & 0.58 & $.23^{**}$ & & \\
    3. AI integrity & 1.48 & 0.58 & $-.30^{***}$ & $.07$ & \\
    4. Traditional integrity & 1.63 & 0.46 & $-.24^{***}$ & $-.15^{*}$ & $.71^{***}$ \\
    \end{tabular}
    \end{ruledtabular}
    \end{table}
    
    \section{Discussion \& Conclusion}
    \label{sec:discussion}
    
    This study compared how often physics students use generative AI and traditional help resources for the same homework functions, and how they judge the academic integrity of each. Three findings stand out. First, for every shared function students used AI more often than its traditional counterpart, yet heavier AI users were not lighter users of traditional resources. Second, integrity judgments were largely consistent across modes and were organized by what the help does rather than by where it comes from; the clearest difference between modes was for obtaining a complete solution, which was judged a milder violation when it came from AI. Third, the excess of AI over traditional use was uneven across functions, and peer-based and course-specific resources retained a substantial role. We discuss each finding in relation to prior work and to the physics context, and then consider implications for homework and assessment.
    
    \subsection{RQ1: AI as an added and partly substituting source of help}
    
    For all five shared functions, students reported using AI more often than the corresponding traditional method, although for checking the answer this result depended on how the traditional sources were combined (see Limitations). The largest differences were for obtaining a complete solution and receiving a hint; for example, 77\% of students rated their frequency of obtaining a complete solution from AI higher than their frequency of obtaining one from traditional sources. Receiving a hint was also the most frequent AI use overall ($M = 3.87$). Because hints are typically sought when a student is stuck, this suggests that, for the students in this sample, AI has become a main source of immediate help at moments of impasse. This differs from the situation reported one year after the public release of ChatGPT, when students in an online introductory physics course still relied mostly on traditional internet resources \cite{kortemeyer2024cheat}. The difference may reflect both the time that has passed since then and the setting of the present study, discussed below.
    
    The preference for AI hints may partly reflect the social cost of asking others. Asking a classmate or a teaching assistant for help involves exposure and delay, and students who perceive such costs tend to avoid seeking help \cite{ryan2001avoiding, micari2021ok}. AI provides a hint immediately and privately, although the present survey did not ask students why they chose one source over another. In ICAP terms, a hint that leaves the next step to the student can support constructive engagement \cite{chi2014icap}, so this use is potentially productive. Whether hints function this way in practice is less clear. Students who frequently requested hints from AI also frequently requested step-by-step guidance ($\rho = .59$) and complete solutions ($\rho = .58$), but these associations were no stronger than that between hints and brainstorming ($\rho = .60$; all $p < .001$) and may largely reflect students' overall level of AI use. They show that the same students use both forms of help, not that one leads to the other. Research on intelligent tutoring systems has documented a related behavior, in which students request successive hints until the last hint reveals the answer \cite{aleven2003help, baker2004off}; a general-purpose chatbot places no limit on such requests. A hint request may therefore be the first step of independent work or the first step toward a complete solution, and the present data cannot distinguish between the two.
    
    The complete-solution result points in the opposite direction. Students reported requesting a complete solution from AI ($M = 3.22$) far more often than copying one from a classmate ($M = 1.99$), from the web ($M = 1.63$), or from past-year solutions ($M = 2.15$). Requesting a complete solution is not necessarily copying it, since a student may study the solution rather than submit it, but when it takes the place of the student's own attempt it corresponds to passive or, at most, active engagement \cite{chi2014icap}. A field experiment in high school mathematics found that unrestricted access to a general-purpose chatbot during practice can improve performance on the practice itself while reducing performance once access is removed \cite{bastani2025generative}, and in a study of physics students working with ChatGPT, nearly half of the ChatGPT-supported solutions were mistakenly accepted as correct, with limited reflection on the tool's output \cite{krupp2024unreflected}. In this sample, then, the form of help most likely to take the place of the student's own work was obtained far more often from AI than from any traditional source.
    
    The higher frequency of AI use did not come at the expense of traditional methods at the student level. The two use composites were positively correlated ($\rho = .23$): students who used AI more also tended to use traditional methods more. This supports the possibility that AI serves as an additional source of help alongside existing ones. A positive cross-sectional correlation, however, does not rule out substitution over time, and may partly reflect individual differences in overall help seeking. Population-level longitudinal data indicate that some substitution does occur: Google searches and Wikipedia page views for core introductory physics concepts declined across more than 20 countries between 2022 and 2025 \cite{ben2026search}. Taken together, these findings suggest that AI has been added to students' repertoire of help sources while partly displacing some of them.
    
    \subsection{RQ2: Integrity judgments follow function more than source}
    
    Students' integrity judgments of AI and traditional methods were strongly correlated ($\rho = .71$), and the same structure appeared in both modes: obtaining a complete solution was judged a violation, whereas hints, explanations, brainstorming, and checking were judged close to legitimate. Students therefore appear to evaluate assistance mainly by its function, that is, by how much of the solution it supplies, and to apply this criterion similarly across sources. Part of this consistency may also reflect individual differences in how strictly students use the rating scale. Within-student comparisons, which are not affected by such differences, point to the same conclusion. Within a single source, a change of function changed the judgment sharply: checking an answer against past-year solutions was judged close to legitimate ($M = 1.41$), whereas copying from them was judged a violation ($M = 3.20$), and a hint from AI ($M = 1.42$) was judged far milder than a complete solution from AI ($M = 2.82$). Within a single function, a change of source changed the judgment little: for four of the five shared functions, the AI--traditional differences were small ($|d_z| \leq 0.26$). This pattern is consistent with earlier findings that students' perceptions of the severity of AI-related misconduct vary considerably \cite{lund2025ai}.
    
    The largest difference between modes concerned the complete solution, which was judged a less serious violation when obtained from AI than when copied from a classmate, the web, or past-year solutions ($d_z = -0.45$). Part of this difference may reflect item wording: the AI item described requesting a complete solution, whereas the traditional items described copying one, a term that already implies misconduct. Beyond wording, our data do not identify the reason, but two explanations are plausible. First, copying from a classmate or from past-year solutions takes the work of an identifiable person, whereas AI output is generated on request and has no evident author. Second, a copied solution can be recognized as identical to its source, whereas AI output is generated anew for each request, so the perceived risk of detection may be lower; perceived risk has been found to be related to how often students use ChatGPT \cite{ortizbonnin2025chat}. For the remaining four shared functions, most students rated the two modes identically, and the differences lay near the bottom of the scale. For hints, brainstorming, and concept explanations, AI help was judged slightly more serious than its traditional counterpart; these differences were statistically reliable but small ($d_z = 0.16$--$0.26$), and the data do not indicate whether they reflect a mild reservation about relying on AI or another factor. Checking the answer was judged slightly less serious from AI ($d_z = -0.14$).
    
    Within each mode, heavier users judged that mode more leniently, and the association was stronger for AI ($\rho = -.30$) than for traditional methods ($\rho = -.15$). The earlier phase of this project found the same association for AI in a structural model that controlled for GPA, gender, concern about dependence, and country \cite{authorpaper2}. Heavier AI users also judged the traditional methods more leniently ($\rho = -.24$), so their leniency is not limited to AI. The reverse association was absent, however: heavier users of traditional methods did not judge AI more leniently ($\rho = .07$), so it is AI use in particular that is associated with a more lenient view of help in general. Positive attitudes toward cheating are among the strongest correlates of cheating among college students \cite{whitley1998factors}. The cross-sectional design does not allow us to determine the direction of these associations: students who regard a practice as acceptable may use it more, or students who use a practice may come to regard it as acceptable.
    
    Taken together, the two research questions point to a single area of concern. The function that students most clearly regard as a violation, obtaining a complete solution, is the one in which AI use most exceeds traditional use, and the one for which students most clearly judged AI more leniently than its traditional counterpart. This is also the function in which the AI and traditional items differ most in wording, and the copying items are the most exposed to social-desirability bias, so the size of both gaps may partly reflect the instrument. The frequency difference is large ($d_z = 1.00$) and in the same direction as for the other four functions, whereas the integrity difference requires confirmation with matched items.
    
    One account of this pattern, which the present data cannot test, concerns how integrity norms are formed. Norms for traditional help, such as the line between comparing answers with a classmate and copying from one, are familiar to students from their early school years, whereas generative AI was adopted within a few years, 
    often without clear university or course policies defining legitimate use, and without instruction on how to use it effectively. Students may have carried their existing norms over to AI, which would be consistent with the close correspondence of integrity judgments across modes. The transfer may be partial, however: a solution generated at the student's own request has no evident author, as noted above, and may feel less like another person's work, which would be consistent with the milder judgment of the complete solution from AI. Because the first result may partly reflect how students use the rating scale and the second partly reflects item wording, neither is evidence of transfer. Alternatively, the milder judgment may follow from use rather than precede it: students who frequently obtain complete solutions from AI may come to regard this practice as acceptable, a post hoc rationalization consistent with the association between heavier AI use and more lenient judgments reported above. Longitudinal studies, and direct measures of whether students regard AI output as their own, could distinguish between these accounts.
    
    \subsection{Where students remained traditional}
    
    The shift toward AI was uneven. ``Remaining traditional'' is used here in a relative sense: even the most frequent traditional practice ($M = 3.19$) was used less often than most AI uses, and the practices discussed below are those for which AI use exceeded traditional use the least. The smallest AI--traditional differences were for concept explanations ($d_z = 0.27$) and brainstorming ($d_z = 0.44$); for these functions only about half of the students used AI more than the traditional alternative. Searching Google or Wikipedia for concepts remained among the most frequent traditional practices ($M = 3.17$). Students appear to retain established sources of conceptual information alongside AI, despite the population-level decline in search activity noted above.
    
    The most frequent traditional practices were also social or tied to the specific course: checking answers against past-year solutions ($M = 3.19$), comparing solutions with a classmate ($M = 3.06$), and working with peers ($M = 2.71$). These resources provide information that AI does not, such as the solution expected by the course staff and the opportunity to discuss a problem with others who are working on the same assignment. Peer discussion is also a recognized setting for learning problem-solving strategies \cite{heller1992teaching, mason2010helping}.  Students may also use these resources to check AI output against a course-specific reference. This would be consistent with the finding that most introductory physics students use AI for their coursework while fewer than half trust AI-generated physics explanations \cite{fouad2026trust}, although our data do not address this directly. By contrast, help from teaching staff ($M = 1.88$) and private tutoring ($M = 1.33$) were rare. Students' willingness to approach instructors depends in part on how open the instructor appears to questions \cite{micari2021ok}, and AI may further reduce the incentive to approach staff with routine questions.
    
    \subsection{The physics context and prior work}
    
    Physics homework differs from writing tasks in that it is built around a chain of reasoning steps and around working through impasses \cite{heller1992teaching}, and several findings reflect this structure. The most frequent AI use was a hint, a form of help that presupposes a partially completed solution, and two of the uses with no traditional counterpart, step-by-step guidance and help with technical mathematical steps, refer to individual steps within a solution. In studies of writing tasks, the main concern has been the generation of a complete text \cite{cotton2024chatting, perkins2023academic}. In physics, help can supply any fraction of a solution, from a single hint to every step, and students' integrity judgments followed this gradient: a complete solution was judged the most serious violation, step-by-step guidance the second ($M = 2.09$), and hints and explanations close to legitimate. The boundary between assistance and misconduct is therefore graded rather than binary, which may explain why step-by-step guidance occupied a gray zone, in which students appear uncertain where legitimate assistance ends. Checking the correctness of a solution, the second most frequent AI use, likewise depends on physics problems having answers that can be verified.
    
    The present study extends the earlier phase of this project \cite{authorpaper2}, which examined the frequency and perceived integrity of AI uses, by placing AI use in the context of the traditional resources available to the same students. The setting of the study is also relevant. Israel is a site of early and intensive AI adoption: it ranked first among all countries in Claude use relative to its working-age population \cite{anthropic2025economic}, and a larger share of its working-age population used generative AI than in the United States \cite{microsoft2026global}. The earlier phase, which included nearly all of the present respondents together with students in the United States, found that the Israeli students used AI more, with the largest differences for hints ($M = 3.85$ vs.\ 2.68) and complete solutions ($M = 3.23$ vs.\ 1.94). That study considered several explanations that its design could not separate: the language of instruction, since fewer worked solutions and other resources are available in Hebrew, and differences between the institutions and between the samples. The levels of AI use reported here may therefore be higher than in settings where adoption has been slower. The same study, however, found that students in the two countries ordered the uses similarly in frequency and almost identically in integrity judgments, and that judgments were related to use to a similar degree, which suggests that the function-based pattern found here is likely to hold more generally, and that the levels observed in Israel may indicate where other settings are heading.
    
    \subsection{Implications for homework and assessment}
    
    The results suggest that the main question is no longer whether students use AI for homework, but which functions they use it for, what guidance is provided to students, and how homework is designed in response to each of these. When calculators became widely available, exercises whose purpose was to evaluate $\sin 37^\circ$ by hand or from tables lost their value, and the questions changed; research on calculator use in mathematics indicates that their introduction did not by itself impair the development of operational skills \cite{ellington2003meta}. AI now plays a similar role for a much wider set of tasks. In early 2023, ChatGPT narrowly passed an introductory physics course while making many of the errors of a beginning learner \cite{kortemeyer2023could}; current models solve many standard introductory physics problems reliably \cite{kortemeyer2026boiling, kuhn2026task}. This has led to calls to rethink homework \cite{ibrahim2023rethinking}, and, as with the calculator, the expectation from students can shift from executing technical steps toward integration, modeling, and judgment. The directions outlined below were not evaluated in the present study; they follow from its findings and are supported by prior work.
    
    \textit{Guidance and AI policy.} Because students judged AI help mainly by its function, a general rule permitting or forbidding AI does not capture the distinctions they draw. The 13 uses examined here, derived from students' own descriptions of how they use AI in physics exercises \cite{carroll2026multi}, together with their integrity ratings, can serve as a basis for course policies that specify which uses are permitted for a given assignment, accompanied by explicit discussion with students of where the boundaries lie, particularly for step-by-step guidance and complete solutions.
    
    \textit{Homework policy.} When homework is graded and unsupervised, its grade no longer provides reliable evidence of mastery \cite{kortemeyer2024cheat, kortemeyer2026boiling}, particularly since obtaining a complete solution from AI was frequent in our sample ($M = 3.22$) and was judged a milder violation than copying. One option is to treat homework primarily as formative practice that carries little or no direct weight, while making its connection to supervised assessment explicit, for example by announcing that part of the exam will be based on the homework problems. Under this arrangement, students have a reason to use AI in ways that support learning, since a copied solution does not prepare them for the exam. The finding that unrestricted AI use during practice can reduce later independent performance \cite{bastani2025generative} provides a concrete basis for communicating this connection to students. The connection can also be made at the level of each student's submission: in an operating systems course of 247 students, an AI examiner questioned each student in a 16-minute text dialogue about specific lines of their own submitted code, and the examination scores tracked students' GPA but not the quality of the submitted code \cite{sarne2026explain}. A similar examination could be applied to physics homework.
    
    \textit{Changing the form of questions.} A second option is to change what homework asks students to do. Instead of asking for a derivation, an assignment can present a claim or a complete solution, possibly generated by AI, and ask students to test it: check its units, examine limiting and edge cases, compare it with an independent estimate, and identify where it fails. This resembles unit testing in software development, in which a result is accepted only after it passes a defined set of checks. Such tasks address a documented difficulty: on a question unfamiliar to most of them, physics students rated a ChatGPT response as scientifically accurate as an expert sample solution \cite{dahlkemper2023how}, and students working with ChatGPT often accept incorrect solutions \cite{krupp2024unreflected}. Checking the correctness of a solution was already one of the most frequent AI uses in our sample ($M = 3.72$); asking students to carry out the checking themselves turns this practice into a task that develops critical evaluation, particularly when part of the checking is carried out under supervision, since unsupervised checking can itself be delegated to AI.
    The same applies to practice problems, which students in our sample also generated with AI ($M = 2.41$):
    AI-generated physics problems can be misaligned with the course, underspecified or internally inconsistent, or accompanied by incorrect solutions \cite{geisler2026when}, so checking such a problem before solving it is itself an exercise in verification. Instructors can also provide practice problems generated with methods designed for this purpose: prompt chaining with tool use produces isomorphic physics problems of significantly higher quality and consistency than simpler prompting \cite{chen2025reliable}. More broadly, testing claims, solutions, and problems in these ways can develop discernment, proposed as an essential objective of education: the ability to ask and frame appropriate questions, to check the answers and place them in context, and to act appropriately on the results \cite{finkelstein2025principled}.
    
    \textit{Projects and simulations.} Because AI reduces the cost of technical work such as programming, data analysis, and interfacing with hardware, instructors can assign tasks that were previously too demanding for homework. Students in our sample already reported using AI for technical mathematical steps ($M = 2.87$), so part of the technical work in homework has already shifted to AI. Students can build a small measurement system, such as a sensor that records the position of a body on an inclined plane, and compare its data with a model of the motion; smartphone-based and low-cost tools already make such measurements accessible \cite{staacks2018advanced}. Alternatively, they can prompt an AI model to build an interactive simulation of a phenomenon. In both cases AI can carry much of the technical work, while the physical reasoning remains with the students: the measurements or the simulation must be validated against analytical solutions and established physical laws \cite{ben2025leveraging}, the same verification practice described above applied to a model rather than to a single solution.
    In interviews on an open-ended computational assignment, physics students who used AI productively limited it to small steps and checked its formulas and code, whereas over-reliance led them to build on flawed model assumptions \cite{fredly2026how}.
    Laboratory instruction has been found to be more effective when it targets experimental practices rather than lecture content \cite{holmes2018introductory}. In a laboratory on electric potentials, students who prompted, refined, and validated an AI-generated simulation, like students who used a prebuilt simulator, scored significantly higher on conceptual assessments than students who used physical equipment \cite{ben2026leveraging}.
    
    \textit{Assessment.} These approaches imply assessment that relies more on projects, on evidence of the solution process, and on transparent reporting of AI use \cite{kortemeyer2026boiling}. Recent work similarly argues that the central challenge AI poses for physics education is one of instructional design rather than of cheating or tool selection \cite{kuhn2026task}. Evidence that a carefully designed AI tutor can produce larger learning gains than in-class active learning \cite{kestin2025ai}, together with evidence that an unrestricted chatbot can impair learning \cite{bastani2025generative}, indicates that the outcome depends on how AI use is structured. The present findings indicate where such structuring is most needed. Students already use AI for potentially productive functions such as hints and explanations, but unlike a tutoring system, a general-purpose chatbot places no limit on successive hints \cite{aleven2003help}. Redesign should therefore address not only the complete-solution use but also the path from a hint to a full solution, for example through tools that limit how far successive hints can go.
    
    \subsection{Limitations}
    
    Several limitations should be considered. First, the data are self-reports, and both use frequencies and integrity judgments may be affected by social desirability; this concern is likely to be strongest for the copying items. Second, the sample was drawn from a single university, mainly from the physics and engineering departments, and the results may not generalize to other institutions or educational systems. Third, participation was voluntary and recruitment was by email, so students who are more interested in AI, or who use it more, may have been more likely to respond. Fourth, the AI and traditional item sets were constructed independently and were not designed as matched pairs. We restricted the comparison to five functions with clear counterparts, but differences in item wording (for example, requesting a complete solution from AI versus copying one from a classmate) and in the number of traditional items per function may still affect the comparison. In particular, where a function matched several traditional items, the traditional score was the mean across those items. Because students may rely on a single traditional source for a given function, this averaging may underestimate traditional use and inflate the AI--traditional differences, particularly for checking the answer and obtaining a complete solution. In a sensitivity check, we compared each student's AI rating with the traditional source that the same student used most often for that function. AI use still exceeded traditional use for obtaining a complete solution ($M = 3.22$ vs.\ 2.42), but not for checking the answer ($M = 3.72$ vs.\ 3.78; Wilcoxon $p = .50$). The three traditional checking items were also only weakly related (Cronbach's $\alpha = .43$ for frequency and .62 for integrity), and the direction of the integrity difference for this function depended on the item: AI checking was judged slightly more serious than comparing solutions with a classmate, but less serious than checking answers online or against past-year solutions. For obtaining a complete solution, by contrast, AI was judged more leniently than each of the three copying sources separately. Results for checking the answer should therefore be read with caution. Fifth, the design is cross-sectional, so the associations between use and integrity judgments cannot be interpreted causally, and the data cannot show whether AI replaces traditional resources over time; longitudinal studies are needed for both questions. Sixth, the survey did not record the AI policies of the participants' courses, so whether course policy shapes integrity judgments of AI could not be examined. Seventh, demographic measures were used to describe the sample; differences by year of study, GPA, or gender were beyond the scope of the present research questions and are left for future analysis. Finally, the survey measured how often students use each resource, not how they use it; as noted above, the data cannot show whether a hint request leads to independent work or to a full solution. Analyses of interaction logs or think-aloud studies could address this question.
    
    \subsection{Conclusion}
    
    Physics students in this sample used generative AI more often than traditional resources for each of the five shared homework functions, while continuing to use traditional resources, particularly peers and course-specific materials. For checking the answer, this result depended on how the traditional sources were combined. Their integrity judgments were consistent across modes and were based mainly on the function of the assistance. The clearest difference was for obtaining a complete solution, which was both the use in which AI most exceeded traditional sources and the one judged most clearly more leniently when it came from AI; because the items for this function differed in wording, the integrity result warrants confirmation with matched items. Since AI now performs much of the technical work that homework was designed to practice, these findings suggest that the purpose of homework should be reconsidered. Homework that asks students to verify claims, to build and validate models and simulations, and to carry out projects with technical substance can use AI as part of the learning process rather than as a way around it.
    
    \section*{AI Disclosure}
    During the preparation of this work the authors used Claude (Anthropic) in order to improve phrasing and language clarity. After using this tool, the authors reviewed and edited the content as needed and take full responsibility for the content of the published article.
    
    \section*{Data Availability}
    The data that support the findings of this article are openly available on Zenodo at https://doi.org/10.5281/\allowbreak zenodo.25562079.
    
    \begin{acknowledgments}
    We thank the students at Bar-Ilan University who took part in this study.
    \end{acknowledgments}
    
    \appendix
    
    \section{Full mapping of AI and traditional items}\label{app:mapping}
    
    Table~\ref{tab:mapping} lists all 13 AI uses and 15 traditional methods and shows how each was treated in the matched comparison. The five shared functions in the first panel are those shown in Fig.~\ref{fig:mapping}; the remaining rows list the items that had no counterpart on the other side and were therefore not compared.
    
    \begin{table*}[htbp]
    \caption{\label{tab:mapping}Mapping of AI and traditional uses. The first panel lists the five shared functions entered into the comparison; the remaining rows account for the uses with no counterpart on the other side. Codes follow the Instrument.}
    \begin{ruledtabular}
    \begin{tabular}{lll}
    Function & AI & Traditional \\
    \hline
    \multicolumn{3}{l}{\textit{Shared functions (compared)}} \\
    Hint & FAI 1 & FTR 1 \\
    Brainstorming & FAI 2 & FTR 2 \\
    Concept explanation & FAI 3 & FTR 15 \\
    Complete solution & FAI 6 & FTR 3, 8, 14 \\
    Checking the answer & FAI 9 & FTR 4, 7, 13 \\
    \multicolumn{3}{l}{\textit{Uses excluded (no counterpart)}} \\
    AI only, no traditional counterpart & FAI 7, 8, 12, 13 & --- \\
    AI only, not asked on traditional side & FAI 4, 5, 10 & --- \\
    AI only, approximate counterpart & FAI 11 & --- \\
    Traditional only, no AI counterpart & --- & FTR 5, 6, 9, 10, 11, 12 \\
    \end{tabular}
    \end{ruledtabular}
    \end{table*}
    
    \FloatBarrier
    
    \bibliography{ref}
    
    \end{document}